\documentclass{aa}

\usepackage{caption}
\usepackage{graphicx}
\usepackage{caption}
\usepackage{etex}
\usepackage{txfonts}
\usepackage{comment}
\usepackage{tikz}
\usepackage[export]{adjustbox}

	\usepackage[utf8]{inputenc}
	\usepackage{amsmath}
 \usepackage{amssymb}
\usepackage[colorlinks=true,linkcolor=bluea,allcolors=blue]{hyperref}

\usepackage[export]{adjustbox}

\begin{document}

   \title{Evidence for disc rotation and sub-kiloparsec scale outflows in the Seyfert 2 galaxy IC\,2560}
   \titlerunning{disc rotation and sub-kiloparsec scale outflows in IC\,2560
}
   
   \author{D. Mulumba\inst{1}
          \and A.~Audibert\inst{2,3}
          \and J.~H.~Knapen\inst{2,3}
          \and S.~Comerón\inst{3,2}
          \and W.~O.~Obonyo\inst{1,4}
          \and P.~Baki\inst{1}
          }

   \institute{Department of Physics, Technical University of Kenya, Nairobi, Kenya\\ \email nthokidorcus@gmail.com
   \and Instituto de Astrofísica de Canarias E-38205, La Laguna, Tenerife, Spain
   \and Departamento de Astrofísica, Universidad de La Laguna E-38206, Tenerife, Spain
   \and Department of Mathematical Sciences, University of South Africa, Cnr Christian de Wet Rd and Pioneer Avenue, Florida Park, 1709, Roodepoort, South Africa.}
   \date{}

 \abstract 
    {Active galactic nuclei (AGN) are vital providers of energy and momentum to the interstellar medium (ISM), and are thought to play a fundamental role in regulating galaxy evolution through feedback processes. The study of the ISM and of outflowing gas components in the central regions of nearby Seyfert galaxies provides crucial insights into the physical mechanisms that couple black hole accretion to galaxy-scale evolution.}
   {We combine \text{high-angular resolution ionised-gas} kinematics from MUSE with molecular gas observations from ALMA to investigate gas flows from sub-parsec to kiloparsec scales in the nearby Seyfert 2 galaxy IC\,2560.}
   {We use strong emission lines within the MUSE spectral range to trace the ionised gas kinematics. We perform a detailed Voronoi binning analysis is performed to ensure sufficient signal-to-noise across the field of view. Each bin is carefully examined in order to disentangle the rotating ionised gas disc from outflowing gas components through multi-component spectral fitting.}  
{The high angular resolution of MUSE data ($\approx 0\farcs7 \approx 140\,\mathrm{pc}$) resolves the innermost structures of IC\,2560. We identify a rotating circumnuclear disc co-existing with ionised gas outflows, demonstrating a direct link between accretion and feedback across multiple gas phases and spatial scales. Diagnostic line ratios show that AGN photoionisation dominates within the inner $\sim 1\,\mathrm{kpc}$. We confirm the presence of a biconical outflow with projected velocities of up to $180 \pm 10 \,\mathrm{km\,s^{-1}}$ and low velocity dispersion values of up to $\sigma = 80 \pm 5 \,\mathrm{km\,s^{-1}}$. From the kinematics, we derive a mass outflow rate of $\dot{M}_{\rm out} = (8.0 \pm 2.1) \times 10^{-2}\,M_{\odot}\,\mathrm{yr}^{-1}$ and a kinetic power of $\dot{E}_{\rm kin} \approx (1.3 \pm 0.4)\times 10^{39}\,\mathrm{erg\,s^{-1}}$, corresponding to a feedback coupling efficiency of $\sim 0.002\%$. Although the inferred mass outflow rate is consistent with empirical relations between outflow rate and AGN luminosity for systems such as IC\,2560, the energetics indicate a weak feedback efficiency. In contrast, IC\,2560 hosts a compact radio jet with power $P_{\rm jet} \approx 10^{43}\,\mathrm{erg\,s^{-1}}$, corresponding to a 
jet coupling efficiency is $\epsilon_{\rm jet} = (0.013 \pm 0.004)\,\%$. Together with the spatial association between the ionised outflow and water megamaser emission, these results strongly favour a jet-driven origin for the outflow rather than a radiatively driven scenario.}
{Our results support a scenario in which a rotating circumnuclear disc co-exists with jet-driven AGN outflows, linking accretion and feedback across multiple gas phases and spatial scales. High angular resolution integral-field spectroscopy is therefore essential for disentangling the complex interplay between nuclear structure and feedback processes in active galaxies.}

 
\authorrunning{D. Mulumba et al.}
  \maketitle
  %
\section{Introduction} 
Understanding how AGN interact with their host galaxies remains a central problem in galaxy formation and evolution. AGN are capable of depositing large amounts of energy and momentum into the surrounding ISM, potentially regulating star formation and shaping the co-evolution of supermassive black holes and their hosts \citep{fabian2012observational, harrison2018agn}. Although this feedback originates from extremely small physical scales of order 
$10^{-3}\,\mathrm{pc}$, characteristic of the accretion disc \citep{cornachione2020quasar, jha2022accretion}, its impact can propagate outward to affect the structure and evolution of the host galaxy as a whole \citep{angles2017black,harrison2024observational}.

Ionised outflows are recognised as key tracers of AGN feedback and are frequently detected in Seyfert galaxies and quasars on scales ranging from tens of parsecs to several kiloparsecs \citep{cano2012observational, cresci2015blowin, harrison2024observational}. Over the past decade, numerous integral-field spectroscopic studies of nearby Seyfert galaxies have resolved ionised outflows on scales of a few tens to hundreds of parsecs, providing detailed information on their morphology and kinematics (e.g., \citealt{cresci2015blowin, venturi2018magnum, shimizu2019multiphase, comeron2021complex,  esposito2024agn,comeron2025spatially}). Nevertheless, several key aspects of AGN-driven outflows remain uncertain. In particular, robust determinations of their geometry, ionisation structure, gas mass, and energetics require a combination of high-quality spatially resolved observations, multi-wavelength constraints, and physically motivated kinematic and photoionisation modelling. Furthermore, estimates of outflow mass, mass outflow rates, and kinetic power remain subject to significant systematic uncertainties mainly arising from assumptions regarding the gas electron density and the conversion between emission-line luminosity and ionised gas mass (e.g., \citealt{cano2012observational, ceci2026miracle}). These uncertainties contribute substantially to the observed scatter in the scaling relations linking outflow properties and AGN luminosity \citep{baron2019discovering, speranza2024multiphase}

In our previous work on the Seyfert 1 galaxy NGC 4593 \citep{mulumba2024gas}, we used Multi Unit Spectroscopic Explorer in narrow field mode (MUSE-NFM) data but we were not able to fully study the central ($\approx 0\farcs8 \approx 143\,\mathrm{pc}$) region because the intense emission from the broad line region (BLR) was present everywhere in the field due to point-spread function (PSF) smearing. This limitation prevented us from cleanly separating the narrow disc component from the broad outflowing gas in the innermost region, resulting in lower-limit estimates for the outflow mass, size, and energetics.

 In this paper, we use the deep and high-quality MUSE wide field mode (MUSE-WFM) observations of the Seyfert 2 galaxy IC\,2560, which achieve an effective resolution of  ($\approx 0\farcs7 \approx 140\,\mathrm{pc}$). Studying Seyfert 2 galaxies avoids the data being affected by a bright central source with extended PSF wings as in NGC 4593.
 
IC\,2560 is an SB(r)b galaxy located at a distance of $41.7 \pm 3.4\,\mathrm{Mpc}$ ($1^{\prime\prime} = 200\,\mathrm{pc}$), as obtained from redshift using data from the NASA/IPAC Extragalactic Database (NED). It is classified as a Seyfert 2 AGN and is known to host 22 GHz $\mathrm{H_2O} $ megamaser emission originating in an accretion disc around the central engine \citep{ishihara2001water,yamauchi2007water}. The observed megamaser spectrum exhibits emission close to the systemic velocity, as well as blue and redshifted complexes offset, approximately symmetrically, by  $\mathrm{{-}200 \,to\,420}\,\mathrm{km\,s^{-1}} $ \citep{braatz2003survey}. This pattern is an indicator of emission from a rotating edge-on disc structure and shows the presence of dense molecular gas near the nucleus.

IC\,2560  is a relatively weak X-ray source, with an observed 2 to 10 keV luminosity of $L_{\rm X} =\,3 \times10^{42}\,\mathrm{erg\,s^{-1}}$ in the innermost $\sim 2\arcsec \times 2\arcsec$ ($400 \times 400\,\mathrm{pc}^2$) that  originates predominantly from a central source \citep{  iwasawa2002chandra, madejski2006x}. 
\cite{cid2004stellar} fitted stellar population synthesis models to the optical spectra obtained with the 1.5 m telescope from the European Southern Observatory (ESO), in the wavelength $3470-5450\,\AA$ for the central 300 pc, showing a possibility of active star formation during the last $1.5\text{--}10\,\mathrm{Myr}$.

The innermost $2\arcsec$ (400\,pc) region exhibits emission-line ratios characteristic of a high-ionisation Seyfert 2 spectrum, with comparatively narrow line profiles of $\mathrm{FWHM} \sim 200\,\mathrm{km\,s^{-1}}$ \citep{schulz2003rotation}. An asymmetry in the [O\,\textsc{iii}] line profile, manifested as a blue excess, was detected in ground-based spectroscopic observations, indicating the presence of an outflow with a projected velocity of $\sim 100\,\mathrm{km\,s^{-1}}$ across a central region of approximately $300 \times 400\,\mathrm{pc}^2$ \citep{schulz2003rotation}. Given the inclination of the host galaxy ($i \approx 63^{\circ}$), and the possibility that the central engine\,— as inferred from $\mathrm{H_2O}$ maser emission — is oriented even closer to edge-on, the intrinsic outflow velocity is likely significantly higher. Its proximity, geometry, and rich emission line spectrum make IC\,2560 an ideal target for studying sub-kiloparsec scale ionised gas flows.

The aim of this paper is to disentangle the ionised gas components in the central regions of IC\,2560, by separating the rotating gaseous disc from the outflowing gas. We investigate the physical properties of the ionised gas outflow and assess its role in the context of AGN feedback, also considering the nuclear region in relation to the presence of the H$_2$O megamaser. The paper is organised as follows. Section \ref{sec: Observations and data} describes the MUSE observations and data reduction procedures; Section \ref{results} presents the results, including the gas morphology, stellar kinematics, emission-line analysis, resolved BPT diagnostics, and the physical properties of the outflow; Section \ref{sec:Discussion} discusses the results in the context of AGN feedback, and Section 5 summarises the main conclusions.

\section{Observations and data processing}\label{sec: Observations and data}
\subsection{MUSE observations}
IC 2560 is included in the MUSE Atlas of Discs (MAD) survey and was observed as part of the MAD guaranteed time observations (GTO) programme carried out between April 2015 and September 2017. The survey data products, including spatially resolved ionised gas kinematics and Baldwin–Phillips–Terlevich (BPT) diagnostic maps for the sample galaxies, are presented in \citet{erroz2019muse} and \citet{den2020muse}. In this work, we extend the analysis of IC\, 2560 by disentangling the kinematic components of the ionised gas and by deriving its physical properties.

We use archival data from the MUSE integral field spectrograph (IFS) at the Very Large Telescope (VLT UT4), taken on February 1, 2017, within the programme ID.098.B – 0551 (PI: Carollo CM.). The total exposure time was 3600 s in a single observation block. We use a fully reduced \citep{delmotte2016validation} science-ready WFM data cube provided by ESO Phase 3 data products. The data cube consists of $\sim300 \times 300$ spaxels, for a total of over 90,000 spectra with a spatial sampling of $0\farcs 2\times 0\farcs 2$ and a spectral resolution going from 1750 at 4650 $\AA$ to 3750 at 9300 $\AA$. The FOV is $60\arcsec \times 60\arcsec$  and the average seeing of the observations, derived directly from measuring the FWHM of the foreground stars is  $\approx 0\farcs7 (\approx 140\,\mathrm{pc}$).

\subsection{MUSE Data processing}
\label{processing}
We analyse the data using adapted versions of the procedures and the codes presented in \citet{comeron2021complex}. These were thoroughly tested and validated for the MUSE data of the Seyfert~2 galaxy NGC~7130, which are comparable to the data used here.

To analyse the MUSE data cube, we use the Galaxy IFU Spectroscopy Tool (GIST), version 3.1.0 \citep{bittner2019gist}, a Python-based framework designed for the scientific analysis of fully reduced integral-field spectroscopic data. GIST combines stellar continuum fitting, emission-line analysis, and Voronoi binning within a consistent framework.

We restrict the wavelength range of the MUSE cube to 4750–7000 $\AA$, which includes the main emission lines required for the kinematic and ionisation analysis, namely  H$\beta$, [O\,\textsc{iii}]\,$\lambda$5007, {[N\,\textsc{ii}]}\,$\lambda$6548, [N\,\textsc{ii}]\,$\lambda$6583, H$\alpha$, [\ion{S}{II}]~$\lambda\lambda6716,6730$. We exclude spectral regions above 7000 $\AA$ because strong atmospheric sky emission lines dominate this wavelength range and can adversely affect emission line fitting.

Prior to binning, we mask defective spaxels identified in the ESO-reduced cube. In addition, we exclude from further analysis spaxels with a negligible continuum signal-to-noise ratio (S/N < 0.1) estimated over the adopted wavelength interval. This masking step is intended only to remove spurious or unusable spectra.

\begin{figure*}
 \sidecaption
  \includegraphics[width=12cm]{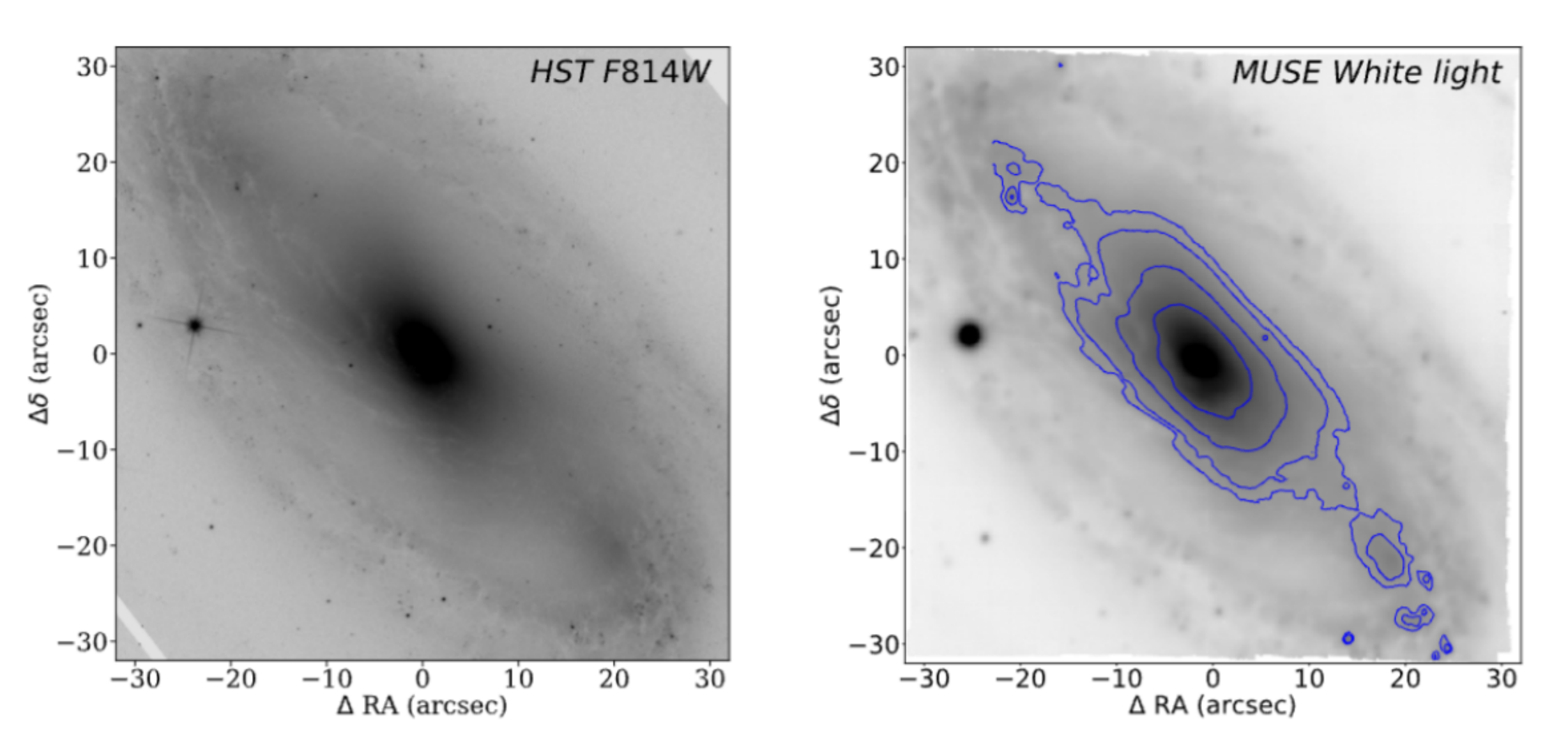}
  \caption{Optical images of IC~2560 over a field of view
  of approximately $60\arcsec \times 60\arcsec$.
  Left: HST/WFPC2 F814W image.
  Right: MUSE white-light image integrated over the
  rest-frame wavelength range 5600--6600~\AA.
  Blue contours trace the MUSE white-light intensity
  at the 85th, 90th, 95th and 98th percentiles of the
  finite pixel intensities within the displayed field,
  highlighting the elongated stellar structure.
  Contours are displayed only within
  $-23\arcsec \leq \Delta\mathrm{RA} \leq 25\arcsec$
  for clarity.}
  \label{Fig.1}
\end{figure*}

Because the MUSE data contain both relatively low-S/N stellar continuum emission and spatially localised high-S/N emission lines, we adopt two independent Voronoi binning schemes using the algorithm of \citet{cappellari2003adaptive}, implemented within GIST. For the stellar component, we compute the median S/N from the rest-frame wavelength range $5580{-}56800\,\text{\AA}$, which does not include any strong emission lines.
We require a target S/N = 50 in the continuum, resulting in 2491 Voronoi bins across the full $60\arcsec \times 60\arcsec$ FOV.

For the ionised gas analysis, we adopt a separate binning strategy based on an H$\alpha$ continuum-subtracted image. We construct the image by integrating the data-cube flux within a 10\,\AA\ window centred on the rest-frame H$\alpha$ wavelength, corresponding to a velocity range of $\pm 228$ km\,s$^{-1}$ around the line centre. We estimate the underlying continuum from an equal-width spectral window located 50\,\AA\ redward of H$\alpha$, corresponding to a velocity of approximately 2284 km\,s$^{-1}$ relative to the H$\alpha$ line centre, and we subsequently subtract it from the line image.

We base our binning on H$\alpha$ because it is the brightest and most spatially extended ionised gas tracer for IC~2560. Basing our binning on weaker lines, such as H$\beta$, would result in excluding spaxels with ionised gas emission detectable in other lines, from which outflow kinematics can be obtained. Weak-line binning would thus defeat our objective of characterising as much of the extent of the outflow as possible. The price to pay for using H$\alpha$ is that we are not able to obtain BPT diagnostics for all the regions for which we have kinematics (Sect.~\ref{bpt}), because BPT is limited by the weakest lines such as H$\beta$.

Binning data can potentially cause velocity gradients within an extended bin to be interpreted as velocity dispersion (similarly to beam smearing in radio astronomy). This does not significantly affect our analysis, however, because large velocity changes occur on scales larger than those of the bins in the kinematic maps presented in Sect.~\ref{emission}.

We adopt a target S/N = 100 for the ionised gas Voronoi binning, resulting in 238 bins for the whole FOV. This high S/N threshold is chosen to minimise parameter degeneracies in the subsequent multi-component Gaussian fitting and to ensure the stable recovery of faint, low-amplitude line asymmetries associated with the outflow. While a spaxel-by-spaxel analysis preserves finer spatial resolution in the high-surface-brightness core, it fails in the outskirts and yields unstable decompositions for weaker lines.

We derive the stellar velocity field and velocity dispersion using the penalized pixel fitting code (pPXF, \citet{cappellari2004parametric}), which performs full spectral fitting of the stellar continuum in each Voronoi bin. We use the E-MILES stellar population models \citep{vazdekis2016uv} based on BaSTI isochrones \citep{pietrinferni2004large}, assuming a \citet{kroupa2001variation} universal initial mass function (IMF) and Solar abundance ratios. We assume an initial velocity dispersion of $50\ \mathrm{km\,s^{-1}}$, and exclude prominent emission and sky lines from the fit using masks of appropriate widths: [\ion{N}{I}]~$\lambda\lambda5198,5200$, [\ion{He}{I}]~$\lambda5875$, [\ion{O}{I}]~$\lambda\lambda6300,6363$, [\ion{N}{II}]~$\lambda\lambda6547,6583$, [\ion{S}{II}]~$\lambda\lambda6716,6730$ (30~\AA); H$\beta$~(75~\AA); [\ion{O}{III}]~$\lambda4958$~(20~\AA); [\ion{O}{III}]~$\lambda5007$~(40~\AA); H$\alpha$~(130~\AA); and the sky line at~$\lambda5577$~(20~\AA).

To study the ionised gas properties, we use the PyGandALF module \citep{sarzi2006sauron, falcon2006sauron} within GIST to perform emission-line fitting at the Voronoi-bin level. Since IC 2560 is classified as a Seyfert 2 galaxy, the broad line region (BLR) is obscured and broad-line contamination is not expected in H$\alpha$. Consequently, any observed line broadening can be attributed to non-rotational gas components, which we interpret as outflowing material. We initially fit a single Gaussian component to each emission line, including H$\beta$, [O\,\textsc{iii}]\,$\lambda$5007, {[N\,\textsc{ii}]}\,$\lambda$6548, [N\,\textsc{ii}]\,$\lambda$6583, H$\alpha$, [\ion{S}{II}]~$\lambda\lambda6716,6730$, using initial guesses of 0 km\,s$^{-1}$ for the velocity and 100 km\,s$^{-1}$ for the velocity dispersion.

We introduce a second Gaussian component only when the residuals from the single-component fit exhibit statistically significant asymmetric wings or clear systematic deviations, and when the additional component significantly improves the fit quality. This approach allows us to separate the dominant rotating disc component from kinematically disturbed gas associated with outflows, while minimising over-fitting and parameter degeneracies.

To reduce the number of free parameters in the fit, we fix the flux ratios of several forbidden-line doublets to their theoretical values \citep{storey2000theoretical}. For [O\,\textsc{iii}]\,$\lambda$4959 and [O\,\textsc{iii}]\,$\lambda$5007, the ratio is 0.335, or [\ion{O}{I}]~$\lambda$6364, [O\,\textsc{i}]\,$\lambda$6300 it is 0.330, for [\ion{N}{i}]~$\lambda $6548 and [N\,\textsc{ii}]\,$\lambda$6583, 0.327. The kinematics of all emission lines are tied to those of H$\alpha$, and the stellar continuum model obtained from pPXF is used as input to PyGandALF. We additionally include a second-order Legendre polynomial to account for small residual mismatches in the continuum shape caused by instrumental response variations and uncertainties in flux calibration.

\begin{figure*}
 \sidecaption
  \includegraphics[width=12cm]{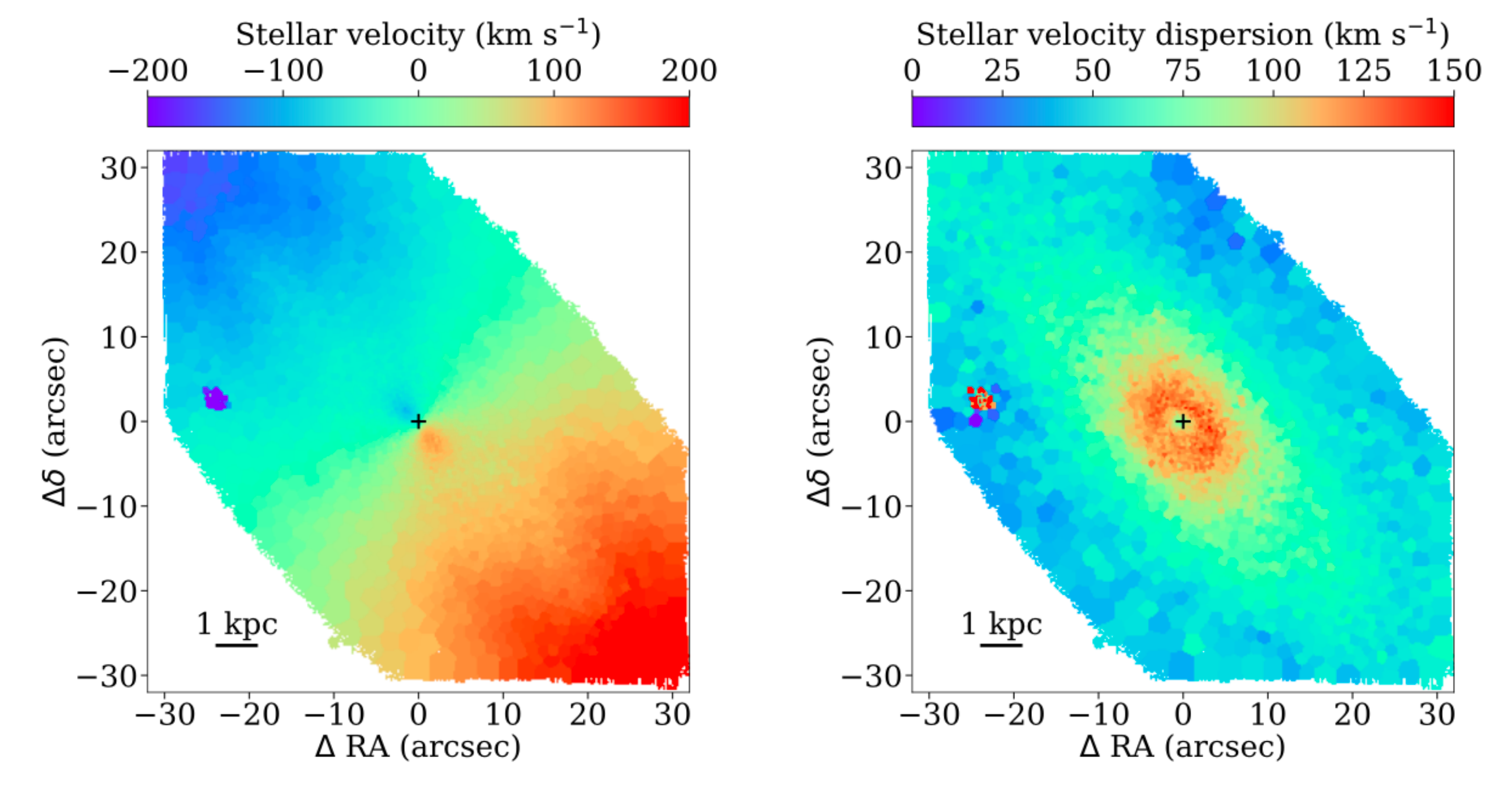}
    \caption{Stellar kinematic maps of IC\,2560. Left panel: Velocity map of the stellar component, where zero velocity corresponds to $z=0.0097$ ($cz = 2925\,{\rm km\,s}^{-1}$). Right panel: Velocity dispersion map of the stellar component.
    The black cross marks the centre of the galaxy, obtained from the point with the highest flux. The physical scale bar is indicated at the bottom left side of the map. The colour scale and units are shown in the bar above each map. North is up and east is to the left}.
   \label{Fig.2}
\end{figure*}

\subsection{MUSE, {\it HST}, and ALMA data}

Figure \ref{Fig.1} presents the optical images of IC 2560 obtained from HST/WFPC3 and MUSE observations. The left panel shows the archival HST/WFPC3 $F814W$ image, while the right panel presents a MUSE white-light image constructed by collapsing the data cube over the wavelength range 5600–6600\,\AA\, both covering a field of view of $60\arcsec \times 60\arcsec$. The HST image provides high-resolution morphological information on the stellar structure of the galaxy, while the MUSE image highlights the distribution of ionised gas and continuum emission within the central regions. Together, these datasets enable a comparison between the galaxy morphology and the kinematic structures derived from the IFU analysis.

To investigate the cold molecular gas component and compare it with the stellar and ionised gas kinematics, we additionally use archival Atacama Large Millimeter/submillimeter Array (ALMA) observations of IC 2560. These data trace the CO(2–1) transition and provide complementary information on the molecular gas distribution and dynamics in the circumnuclear region.

IC 2560 was observed with the 7~m Atacama Compact Array (ACA) for a total on-source integration time of 6.6~hours under programme ID 
\mbox{2021.1.01295.S} (PI: G. Venturi). The calibrated data cube has a synthesized beam size of $6\farcs82 \times 4\farcs21$ at a position  angle of $-81.37^\circ$ corresponding to the effective spatial resolution of the observations. The spectral axis is sampled with a channel width of $10.3\text{ km s}^{-1}$ at $227.392\text{ GHz}$, and the root-mean-square noise level is $\sigma_{\text{rms}} = 3\text{ mJy beam}^{-1}$ per channel.

To characterise the molecular gas kinematics, we construct integrated intensity (moment~0), velocity field (moment~1), 
and velocity-dispersion (moment~2) maps from the $\mathrm{CO}(2\text{--}1)$ emission cube. The maps are used to compare the cold molecular gas morphology and kinematics with those of the stellar and ionised gas components derived from the MUSE observations. This 
comparison allows us to investigate whether the ionised outflow is 
spatially connected to the molecular gas distribution and to assess the broader multi-phase gas structure in the nuclear region of IC~2560.

In addition, we retrieved the 183\,GHz radio continuum image from the ALMA archival data products (ID 2018.1.00321.S, PI: D. Pesce; \citealp{pesce2023183}). The continuum emission is used to examine the nuclear radio morphology and its spatial relationship with the stellar and ionized gas kinematics. 

 \section{Results}
\label{results}
\subsection{Morphology}
\label{morphology}

The HST and MUSE images reveal an elongated stellar structure consistent with a bar, oriented approximately along the north-east to south-west (NE--SW) direction, with the intensity contours in Fig.~\ref{Fig.1} highlighting the combined bulge and bar contributions \citep[see also][]{gao2019carnegie}. Both images also show dust lanes and spiral structure together with a bright nuclear region at the galaxy centre. The bar may contribute to shaping the circumnuclear morphology, although its dynamical influence cannot be established from these images alone.
Previous studies have reported strong nuclear emission-line activity, water megamaser emission, and X-ray signatures associated with an AGN, indicating ongoing accretion onto the central supermassive black hole \citep{ishihara2001water, madejski2006x, yamauchi2007water}.

\subsection{Stellar kinematics}\label{stellar}
Figure \ref{Fig.2} presents the stellar velocity and velocity dispersion maps derived from the pPXF analysis of the Voronoi-binned MUSE data. The stellar velocity field reveals a rotating structure extending across the FOV, together with a kinematically distinct circumnuclear structure within the inner $\sim$5$^{\prime\prime}$ ($\sim$1 kpc).

The large-scale structure hereafter referred to as the main disc displays a regular rotation pattern, with the north-east side approaching and the south-west side receding, reaching projected velocities of up to approximately $\pm 180$ km\,s$^{-1}$. Within the central $\sim$5$^{\prime\prime}$, an inner rotating component, hereafter referred to as the nuclear disc, follows the same kinematic orientation but exhibits lower projected velocities of up to approximately $\pm 120$ km\,s$^{-1}$. 

The stellar velocity dispersion map reaches peak values of $\sigma \approx 130$ km\,s$^{-1}$ within the bulge-dominated region and decreases markedly towards the nucleus. This central depression in velocity dispersion, commonly known as a $\sigma$-drop, is often interpreted as evidence for a dynamically cold circumnuclear stellar component embedded within a hotter bulge population \citep{comeron2008morphology, de2008stellar}. Such features are frequently associated with nuclear discs formed through gas inflow and subsequent star formation.

The stellar kinematics, therefore indicate the presence of a dynamically distinct nuclear disc embedded within the larger-scale stellar disc, providing an important framework for interpreting the ionised and molecular gas kinematics discussed in the following sections.

\subsection{Emission lines kinematics}\label{emission}
\begin{figure*}
 \sidecaption
  \includegraphics[width=12cm]{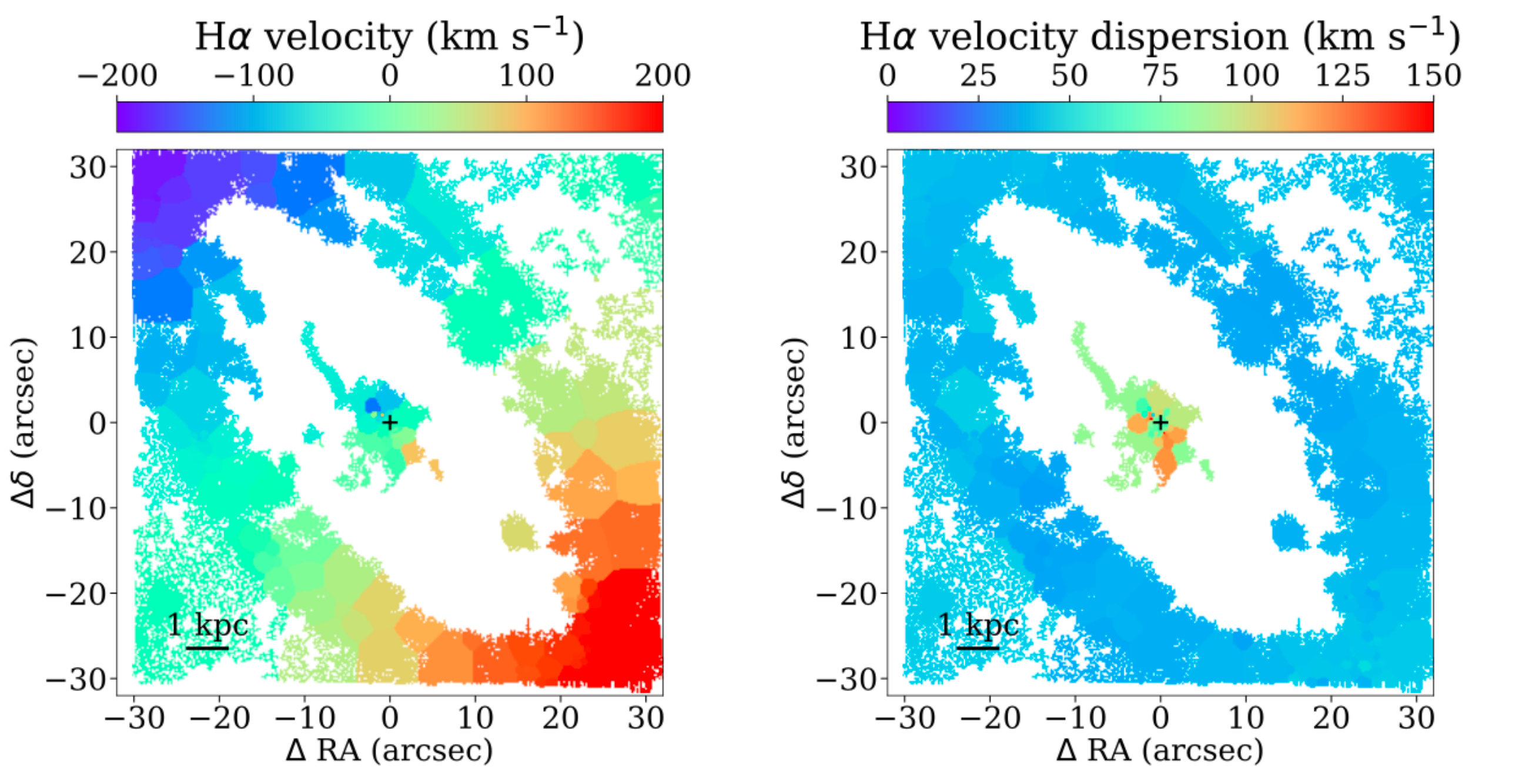}
    \caption{ Left: Single Gaussian component H$\alpha$ velocity map derived from the MUSE observations. 
    Right: Single Gaussian component H$\alpha$ velocity dispersion map. The black cross marks the nucleus, and the horizontal bar indicates a projected scale of 1 kpc.
    }
    \label{fig:3}
\end{figure*}

We investigate the ionised gas kinematics in IC 2560 using the H$\alpha$ emission line extracted from the Voronoi-binned MUSE cube. 
The emission-line profiles were analysed on a bin-by-bin basis using Gaussian decomposition. In Fig. \ref{fig:3}, the left and the right panels show the single-component H$\alpha$ velocity and velocity dispersion maps for the whole FOV respectively. They reveal an ordered disc rotation broadly consistent with the stellar kinematics \ref{stellar}. The main gas disc  reaches projected velocities of approximately $\pm 200$ km\,s$^{-1}$, while the nuclear gas disc exhibits lower projected velocities of approximately $\pm 100$ km\,s$^{-1}$ with high velocity dispersions of up to $120$ km\,s$^{-1}$. The white regions in the maps correspond to locations with low H$\alpha$ emission. 

\begin{figure*}
 \sidecaption
  \includegraphics[width=12cm]{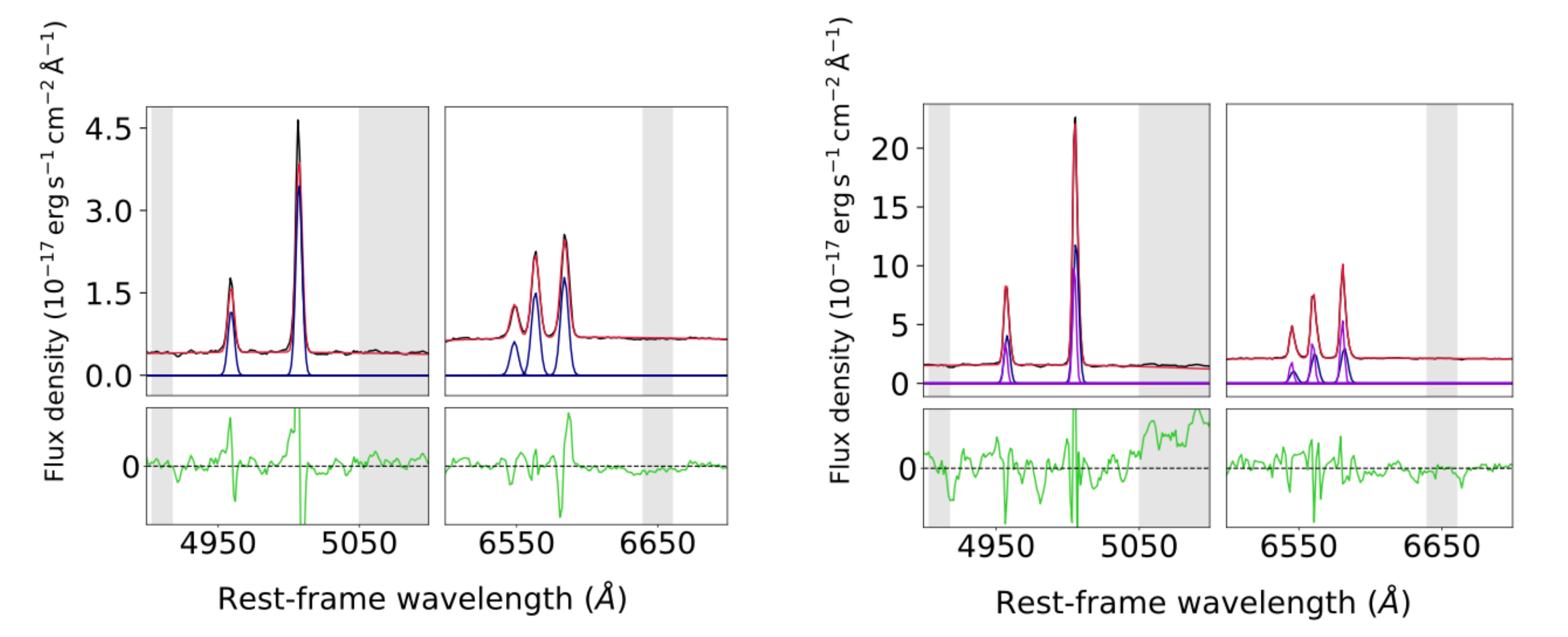}
    \caption {Examples of emission-line bin spectra fitted with one Gaussian component (left) and two Gaussian components (right). In both cases, the masked regions are marked with grey, the black curve represents the data, and the red represents the best fit. The blue represents the first component fit, and the purple represents the second component fit only for the right panel. The residuals are shown in green in the lower panels, with dashed horizontal lines marking zero residual.} 

\label{Fig.4}
\end{figure*}

We focus our analysis on the inner $\sim$5$^{\prime\prime}$ nuclear region, where ionised gas is present and signatures of outflowing material may be detected. In this region, some bins require a single  Gaussian fit, which is a narrow component characterised by lower velocity dispersion and velocities consistent with the nuclear disc rotation, as shown in the left panel of Fig. \ref{Fig.4}. Other bins exhibit asymmetric emission-line profiles and broad wings that require an additional Gaussian component, broader than and kinematically shifted relative to the component tracing disc rotation. This is interpreted as ionised outflowing and/or highly turbulent gas. This classification is motivated by the combined evidence of asymmetric emission-line wings, kinematic deviations from the disc velocity field, and spatial continuity of the disturbed component across adjacent bins.

\begin{figure*}
 \sidecaption
  \includegraphics[width=12cm]{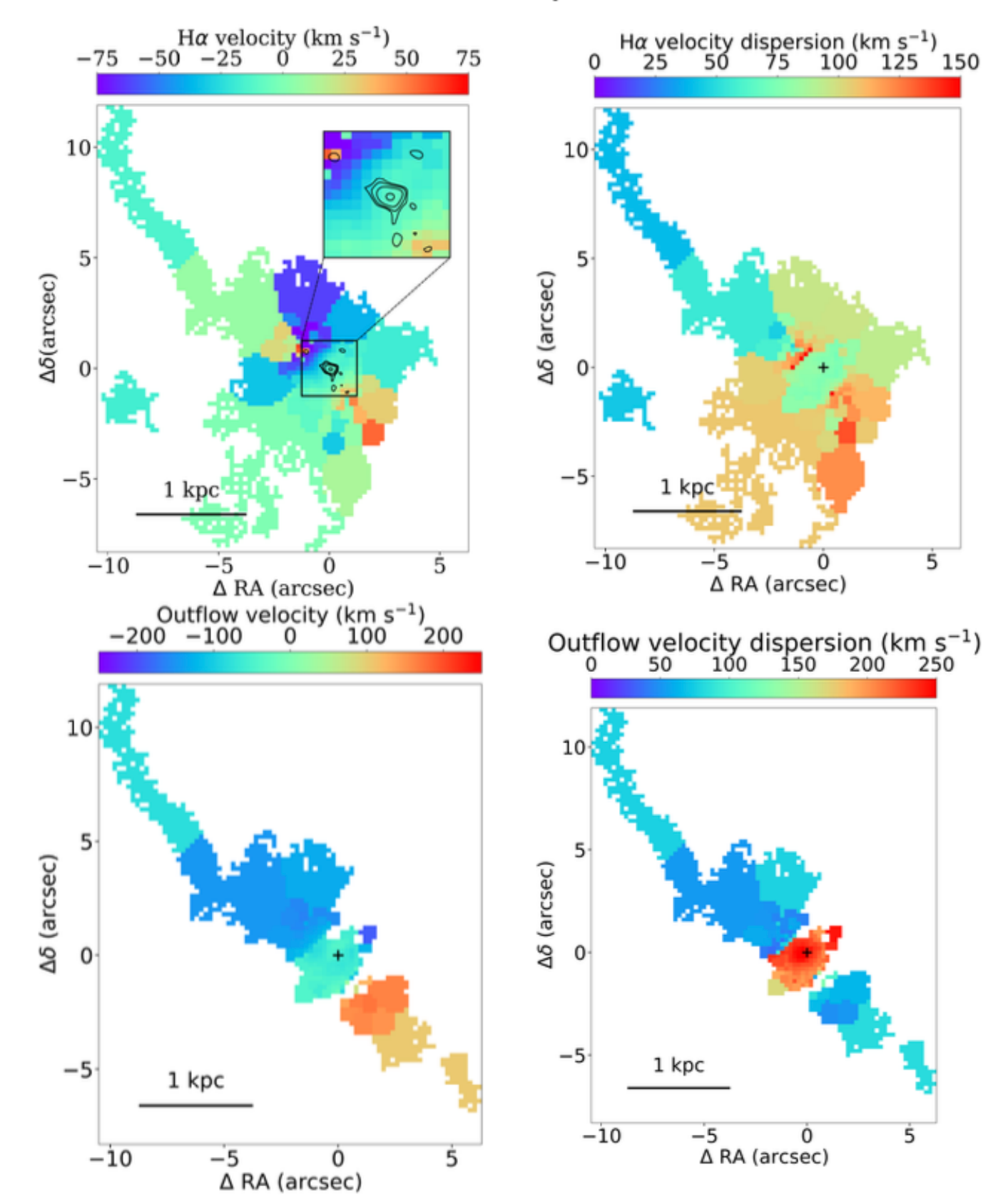}    \caption {The ionised-gas kinematic maps of IC 2560 derived from the $H\alpha$ emission line. Top row: velocity (left) and velocity dispersion (right) maps of the rotating ionised-gas disc component. Black contours overlaid on the velocity map trace the ALMA 183GHz radio continuum emission, with the inset showing an enlarged view of the $2\arcsec \times 2\arcsec$ nuclear region. The radio contours are drawn at 2, 3, 5, and $10\,\sigma$ where the local rms noise is \(\sigma_{\rm rms}=5.64\times10^{-5}\) Jy beam\(^{-1}\). Bottom row: velocity (left) and velocity-dispersion (right) maps of the kinematically disturbed component identified with the ionised outflow. The black cross marks the galaxy nucleus, and the horizontal bar indicates a projected physical scale of 1 kpc. North is up and east is to the left.} 
\label{Fig.5}
\end{figure*}

The kinematic maps of the separated components are shown in Fig. \ref{Fig.5}. The top panel displays the rotating disc component, characterised by projected velocities of up to approximately $\pm 80$ km\,s$^{-1}$ and a  velocity dispersion of up to  120 km\,s$^{-1}$. The black contours overlaid on the velocity map in Fig.\,\ref{Fig.5} trace the ALMA 183GHz radio continuum emission \citep{pesce2023183}, with the inset showing an enlarged view of the $2\arcsec \times 2\arcsec$ nuclear region. The continuum is slightly elongated along the SW direction which may indicate the presence of a compact jet. The bottom panels show the disturbed component identified as the ionised outflow which clearly separate into two distinct kinematic regions. The innermost region is a centrally elongated structure with a radius of $2\farcs5 $, offset towards the southern side.
This nuclear region exhibits line-of-sight velocities close to systemic ($0 \pm 5\,\mathrm{km\,s^{-1}}$) and an elevated velocity dispersion reaching $255\,\mathrm{km\,s^{-1}}$. These properties may arise from unresolved approaching and receding outflow components, turbulent motions, and/or jet--ISM interactions. Since the contribution of outflowing gas cannot be uniquely determined, we exclude this region from the outflow calculations. The derived ionised outflow mass should therefore be regarded as a lower limit with respect to this exclusion, for the adopted electron density and luminosity-to-mass conversion. The mass outflow rate and kinetic power may likewise be underestimated.

At projected radii of $2\farcs5$--$5\arcsec$, the additional fitted emission-line component reaches line-of-sight velocities of approximately $\pm180\,\mathrm{km\,s^{-1}}$ and velocity dispersions of up to $80\,\mathrm{km\,s^{-1}}$. Asymmetric line profiles, velocity deviations from the rotating disc component, and spatial coherence across neighbouring bins support an outflow interpretation. The blueshifted emission to the north-east and redshifted emission to the south-west are consistent with a biconical flow along the NE--SW direction, although the three-dimensional geometry is not uniquely constrained.

\subsection{Resolved BPT diagrams: ionisation mechanisms}\label{bpt}

 \begin{figure*}
 \sidecaption
  \includegraphics[width=12cm]{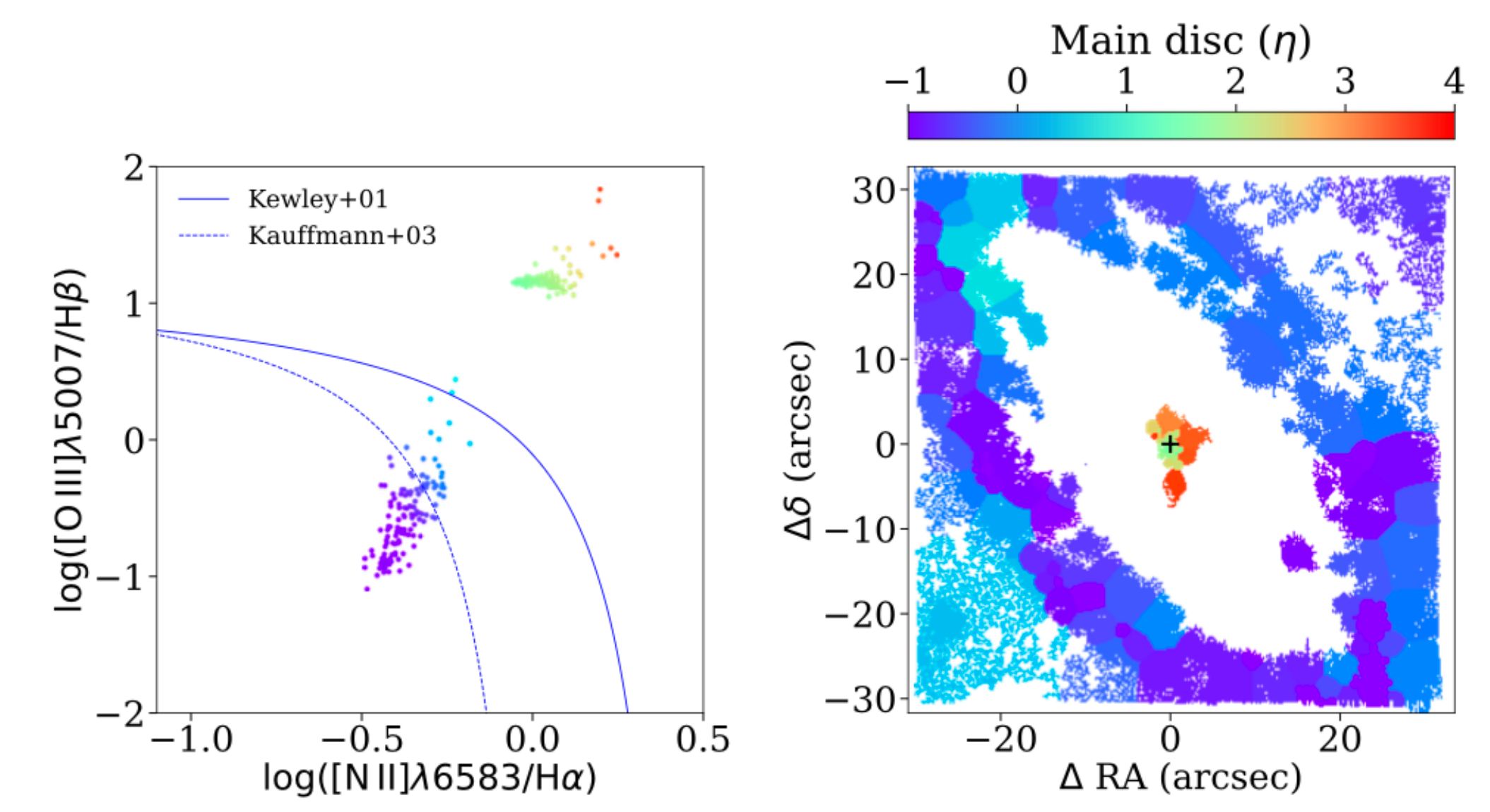}
\caption{Left: Resolved BPT
$\log([\mathrm{O\,III}]/\mathrm{H}\beta)\ \mathrm{vs.}\
\log([\mathrm{N\,II}]/\mathrm{H}\alpha)$ diagram of the FOV of
$60\arcsec \times 60\arcsec$ for each bin with S/N $>3$ in each line.
Right: The associated spatial distribution of the bins in the left.
The parameter $\eta$ is defined by \cite{erroz2019muse} as an indicator
of the strength of the ionisation mechanism.}
\label{Fig.6}
\end{figure*}

\begin{figure*}
 \sidecaption
  \includegraphics[width=12cm]{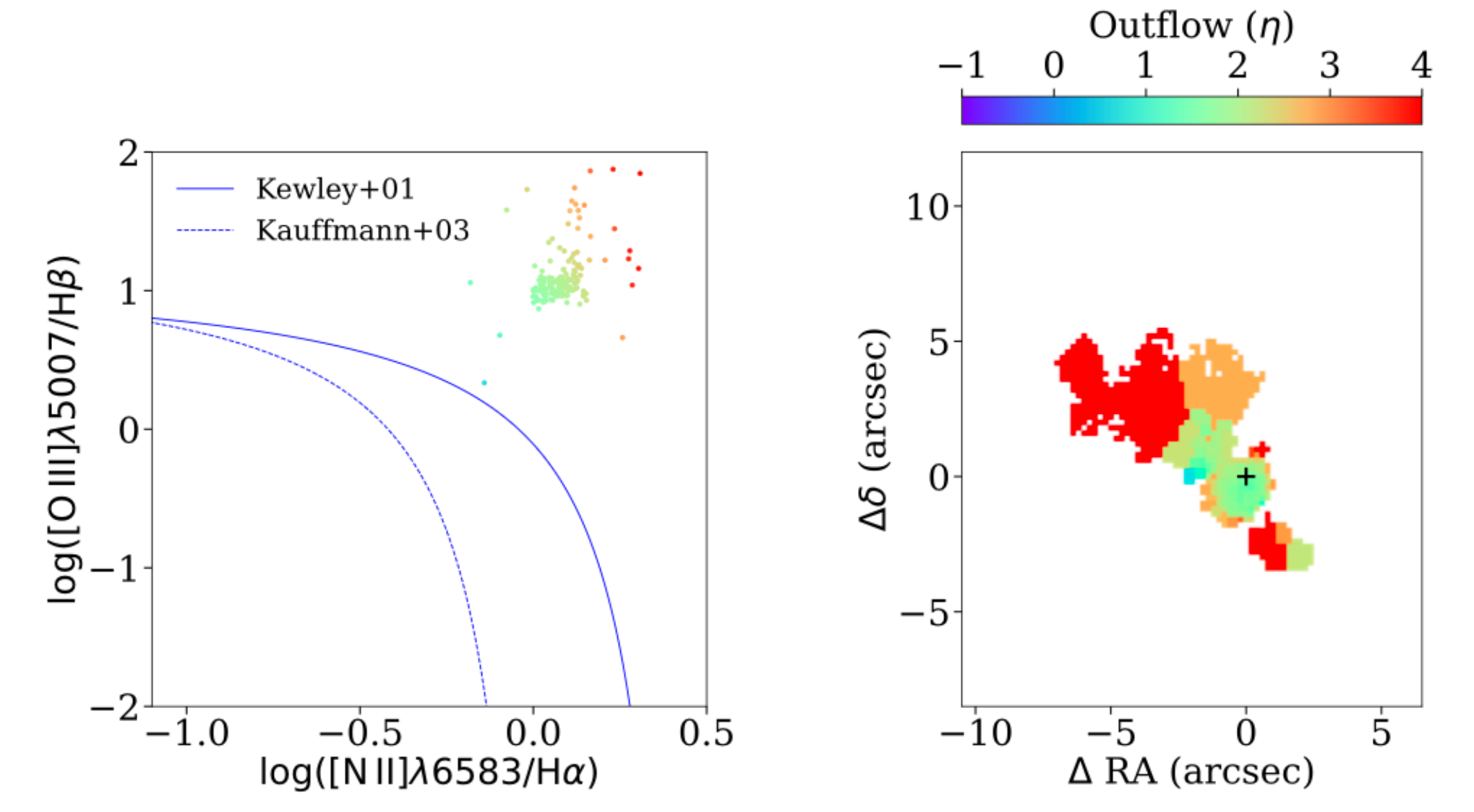}
\caption{Same as Fig.~\ref{Fig.6}, but for the innermost
$10\arcsec \times 10\arcsec$, showing BPT maps for the outflow component.}
\label{Fig.7}
\end{figure*}

To study the mechanism(s) that ionise the central region of IC\,2560, we fit the broad components of the BPT lines [O\,\textsc{iii}]\,$\lambda$5007 and [N\,\textsc{ii}]\,$\lambda$6583, H$\alpha$, and H$\beta$. We then use the BPT diagnostic diagram \cite{baldwin1981classification} to produce resolved ionisation diagnostic maps of the whole galaxy (see Fig. ~\ref{Fig.6}), and of the disc and outflow components for the nuclear region (see Fig. ~\ref{Fig.7}).
The solid curve on these BPT diagrams indicates the theoretical upper limit to pure star formation from \cite{kewley2001theoretical}, while the empirical limit from \cite{kauffmann2003host} is indicated with the dashed curve. We use the parameter $\eta$ defined by \cite{erroz2019muse} as an indicator of the strength of the ionisation mechanism. The region below the dashed line is considered to be ionised by star formation ($\eta < -0.5$), and the region above the solid line is ionised by the AGN ($\eta > 0.5$). The region between the two lines is considered composite and is ionised by a mix of the two mechanisms.

The right panel of Fig. \ref{Fig.6} shows photoionisation by star formation in the outer part of the galaxy, while the central region is highly photoionised by the AGN. The right panels of Fig.~\ref{Fig.7} show the detailed spatial distribution of $\eta$ values in the outflow. It reveals higher ionisation parameter values in the NW side in the radial range $\sim\,$0\,-5\arcsec(0\,-\,960\,pc) and in the SE side between $\sim\,2\farcs5 \times 4\farcs$\, (500\,-\,800\,pc) of the galaxy ($\eta > 4$), as well as values of $\sim 1.5 < \eta \lesssim 2.5$ \,in the centre. These values are highly indicative of AGN ionisation.

\subsection{The cold molecular gas kinematics}\label{molecular gas}

\begin{figure*}
 \centering
 \includegraphics[width = 17cm]{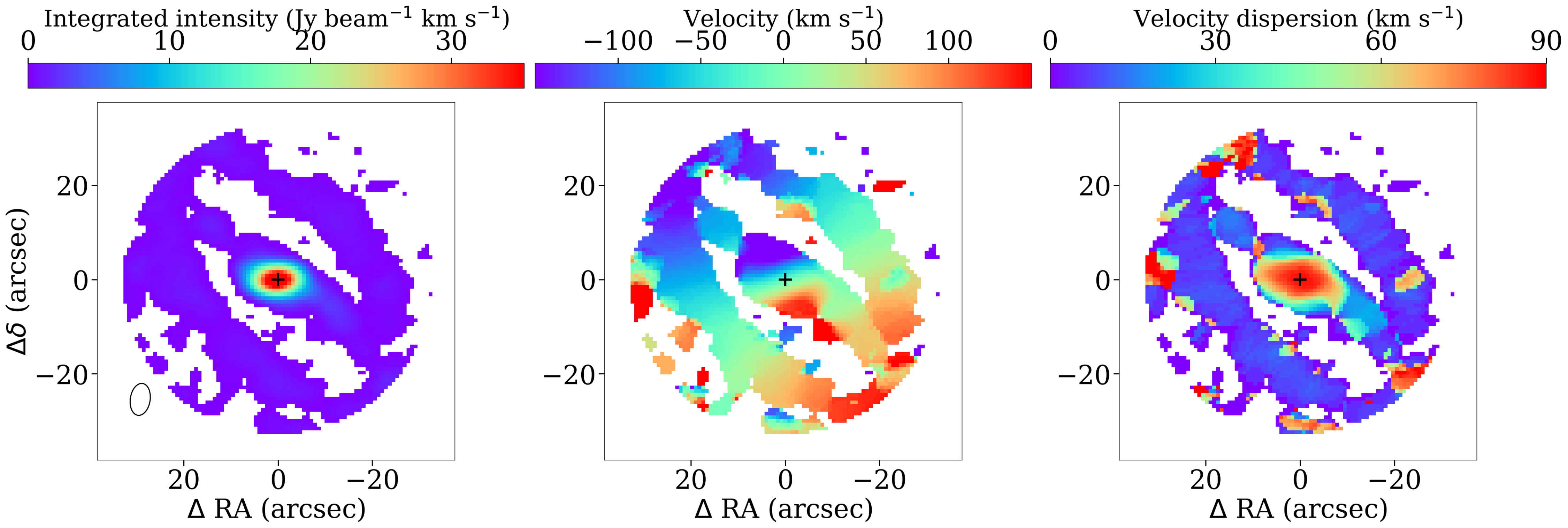}

\caption{CO(2--1) moment maps from the ACA 7\,m observations: integrated intensity (left), line-of-sight velocity (middle), and velocity dispersion (right). The maps were generated over $\pm290\,\mathrm{km\,s^{-1}}$ relative to systemic using a $5\sigma$ emission threshold. The black ellipse in the lower-left panel indicates the synthesised beam ($6\farcs82 \times 4\farcs21$). Unresolved velocity gradients may contribute to the enhanced central line widths, while isolated outer dispersion peaks may be sensitive to noise and masking.}

\label{Fig.8}
\end{figure*}

To trace the distribution and kinematics of the cold molecular gas, we analysed the ALMA CO(2--1) data cube using the Common Astronomy Software Applications package (CASA; \citealt{mcmullin2007casa}). Moment maps were generated with the \texttt{immoments} task after restricting the analysis to the velocity range of $\pm 290~\mathrm{km\,s^{-1}}$, corresponding to the channels where significant CO emission is detected. A $5\sigma$ threshold was applied to exclude low S/N emission and minimise contamination from noise.

Both primary-beam-corrected (PBCOR) and non-primary-beam-corrected (non-PBCOR) data cubes were available. For the purpose of generating the moment maps presented in this work, we used the non-PBCOR cube. This choice was motivated by the large angular extent of the galaxy, for which the outer molecular ring lies in regions where the primary-beam correction substantially amplifies the noise.

Figure ~\ref{Fig.8} presents the molecular-gas intensity, velocity, and velocity-dispersion maps obtained from observations with the ACA 7\,m array. The intensity map shows a high emission concentration within the inner $5\arcsec$, consistent with a circumnuclear molecular disc. The velocity field spans approximately $\pm120\,\mathrm{km\,s^{-1}}$, while the velocity dispersion reaches $\sim90\,\mathrm{km\,s^{-1}}$ within the inner $5\arcsec$. This central concentration may be associated with the kinematically decoupled inner stellar disc. The molecular-gas morphology and kinematic orientation are broadly similar to those of the stellar and ionised-gas components (Sects.~\ref{stellar} and~\ref{emission}).

At larger scales, the outer molecular ring, at approximately $20\arcsec$, corresponds spatially to the ionised-gas ring traced by the MUSE observations. The BPT classification in this region is consistent with ionisation dominated by star formation, supporting an association between the molecular gas and ongoing star formation. The region between the circumnuclear disc and the outer ring shows relatively weak molecular emission, consistent with the reduced ionised-gas emission.

\subsection{Physical properties of the outflowing gas}

To estimate the outflow energetics, we use the H$\alpha$ flux associated with the broad/outflow component which is measured by summing the fitted H$\alpha$ flux over all Voronoi bins assigned to the outflow. We correct the luminosity for dust attenuation using the Balmer decrement, assuming an intrinsic Case B value of $\mathrm{H}\alpha/\mathrm{H}\beta = 2.86$ and adopting the attenuation law with $R_V = 4.05$ . The resulting de-reddened H$\alpha$ luminosity is $L_{\mathrm{H}\alpha} = (4.9 \pm 1.0)\times 10^{40}\,\mathrm{erg\,s^{-1}}$, where the uncertainty includes the flux measurement and the luminosity distance.

The ionised gas mass is then estimated using Eq.1 as shown in \cite{rose2018quantifying},
\begin{equation}
    M_{\rm out} = \frac{L\Big({\rm H}\alpha\Big)_{{\rm corr}}\,m_{\rm p}}{{\alpha_{{\rm H}\alpha}^{\rm eff}}\,h\nu_{{\rm H}\alpha}\,n_{\rm e}} ~,
 \label{Eq.1}
\end{equation}

The proper estimation of the ionised outflow mass faces challenges related to the calculation of the electron density $n_e$ \citep{ speranza2022warm, holden2023outflow, esposito2024agn}. Many studies use a method based on the [S\,{\textsc{ii}] doublet ratio \citep{osterbrock2006astrophysics}. However, recent studies have shown that this method has limitations: the ratio becomes insensitive at densities above $\sim10^{4}\,\mathrm{cm^{-3}}$, leading to potential underestimates of the true density in high-density regions \citep{kakkad2018spatially, davies2020ionized}. Some other studies adopt certain standard values for electron density (e.g. \citealt{fiore2017agn}), recent integral field work demonstrates that electron density can vary by orders of magnitude within the same outflow region, challenging this assumption  \citep{holden2026electron}. 

To estimate the electron density $n_e$, we use a method that relies on the ionisation parameter of the ionised gas and the known location of the gas with respect to the central source \citep{baron2019discovering, de2023radio}. This is given by:
\begin{equation}
n_{e} \approx 3.2 \left( \frac{L_{\mathrm{bol}}}{10^{45}\ \mathrm{erg\ s^{-1}}} \right)
\left( \frac{R}{1\ \mathrm{kpc}} \right)^{-2}
\left( \frac{1}{U} \right)\ \mathrm{cm^{-3}},
\label{Eq.2}
\end{equation}
where $L_{\mathrm{bol}}$ is the AGN bolometric luminosity. The outflow radius, $R_{\mathrm{out}}$, is measured after excluding the high-dispersion central region. It is the projected distance from the nucleus to the outermost spatially coherent outflow-dominated bins, corresponding to $R_{\mathrm{out}}$ = $2.5^{\prime\prime} \pm 0.5^{\prime\prime}(0.5 \pm 0.1)\text{ kpc}$
and $U$ is the ionisation parameter, obtained from the following expression;

\begin{equation}
\begin{aligned}
\log U =\;&
a_{1}
+ a_{2}\,\log\left(\frac{[\mathrm{O\,III}]\,\lambda5007}{\mathrm{H}\beta}\right)
+ a_{3}\,\log^{2}\left(\frac{[\mathrm{O\,III}]\,\lambda5007}{\mathrm{H}\beta}\right) \\
&+
a_{4}\,\log\left(\frac{[\mathrm{N\,II}]\,\lambda6583}{\mathrm{H}\alpha}\right)
+ a_{5}\,\log^{2}\left(\frac{[\mathrm{N\,II}]\,\lambda6583}{\mathrm{H}\alpha}\right),
\end{aligned}
\label{eq:ionisation_parameter}
\end{equation}
where $a_1 = -3.8$, $a_2 = 0.19$, $a_3 = 0.78$, $a_4 = -0.25$, and $a_5 = 0.34$ are constants that are determined by \citet{baron2019discovering}. 

From the above values, we estimate an electron density of \(n_{\mathrm e}=500^{+500}_{-250}\,\mathrm{cm^{-3}}\), where the quoted range corresponds to a typical uncertainty of ±0.3 dex \citep{holden2023outflow}, rather than a formal propagation of the input uncertainties}. Since $M_{\mathrm{out}} \propto n_{\mathrm e}^{-1}$, this uncertainty dominates the error budget of the
outflow mass and energetics.

We calculate the mass outflow rate using the equation below, 
\begin{equation} 
          \dot{M}_{\rm out} = \frac{M_{\rm out} {V_{\rm out}}}{R_{\rm out}}~,
\label{Eq.4}
\end{equation} 
The outflow velocity $V_{\mathrm{out}}$, obtained as $V_{\mathrm{out}}$ $\pm180\,\mathrm{km\,s^{-1}}$, is measured from the broad-component velocity map in Fig. \ref{Fig.5}. All the projected velocity amplitude and velocity dispersion values used in this work are derived from visual inspection of their respective maps by identifying the dominant  structures and assigning representative values.  
The measured outflow velocities traces the projected centroid of the additional fitted Gaussian component.  Projection effects and the exclusion of the central broad component may further cause us to underestimate the mass of the outflow.
Using the above values, we obtain $\dot{M}_{\rm out} = (8.0 \pm 2.1)\times 10^{-2}\,M_{\odot}\,\mathrm{yr^{-1}}$.

We estimate the kinetic power $\dot{E}_{\text{kin}}$ of the outflow by using Eq.~5 below, as in \citet{rose2018quantifying}.
\begin{equation} 
          \dot{E}_{\rm kin} = \frac{\dot{M}_{\rm out}}{2} (V_{\rm out}^2 + 3\sigma^2),
\label{Eq.5}
\end{equation}
 The resulting value of the kinetic power is $\dot{E}_{\rm kin} \approx (1.3 \pm 0.4)\times 10^{39}\,\mathrm{erg\,s^{-1}}$.
In the following section we will discuss these values in relation to the galaxy properties. 

\section{Discussion}\label{sec:Discussion}
\subsection{IC\,2560 and other spatially resolved ionised outflow studies}
From our MUSE observations, we identify a bi-conical ionised
outflow extending along the NE–SW direction, with projected
maximum velocities $180\,\mathrm{km\,s^{-1}}$. This is higher than what
was previously reported by \citep{schulz2003rotation}, who measured an outflow with a projected velocity of $100\,\mathrm{km\,s^{-1}}$. 
Differences in spatial sampling, spectral decomposition, and velocity definitions may contribute to this discrepancy. Nevertheless, our value remains a lower estimate of the intrinsic speed of the fastest outflowing gas due to the mentioned projection and inclination effects.

We estimate a mass outflow rate of $\dot{M}_{\rm out} = (8.0 \pm 2.1)\times 10^{-2}\,M_{\odot}\,\mathrm{yr^{-1}}$ and a kinetic power of $\dot{E}_{\rm kin} \approx (1.3 \pm 0.4)\times 10^{39}\,\mathrm{erg\,s^{-1}}$. The intrinsic X-ray luminosity of IC\,2560 is $L_{\mathrm{X}} \simeq 3 \times 10^{42}\,\mathrm{erg\,s^{-1}}$
\cite{iwasawa2002chandra}, based on their $2-10$ keV  Chandra observations. To estimate the AGN bolometric luminosity, we apply a standard X-ray bolometric correction appropriate for Seyfert galaxies. Adopting $k_{\mathrm{bol}} \sim 20$ (e.g., \citealt{marconi2004local, lusso2012bolometric}), we derive a bolometric luminosity of $\mathrm{6\times10^{43}\,erg\,s^{-1}}$.  
 To estimate the coupling efficiency, we divide the outflow kinetic energy by the bolometric luminosity of the AGN, $\epsilon = \dot{E}_{\rm kin}/L_{\rm bol} \approx (2.2 \pm 2.3)\times 10^{-5}$, where the uncertainty is dominated by the bolometric correction. This confirms that only a very small fraction of the bolometric output is converted into mechanical energy in the ionised outflow.
 
To contextualise the kinetic power derived for the ionised outflow in IC 2560, we compare with other spatially resolved studies of AGN-driven outflows. Integral field measurements of nearby Seyferts reveal a range of ionised outflow velocities and energetics (accelerated by low-power jets of less than $\mathrm{10^{44}\,erg\,s^{-1}}$)  with mechanical feedback on scales of $\sim 200$ pc to a few kpc, and with kinetic powers frequently in the range $\mathrm{10^{39}- 10^{43}\,erg\,s^{-1}}$ 
\citep{venturi2021magnum}. The AGNIFS survey of 33 nearby AGN hosts identifies ionised gas kinematically disturbed regions (KDRs) in 31 galaxies of their sample. They attribute the KDR as being produced by AGN outflows. They report on the ionised gas mass outflow rates in the ranges of  $\mathrm{10^{-3}- 10^{1}\,M_{\odot}\,{\rm yr}^{-1}}$, and kinetic powers in the ranges of  $\mathrm{10^{37}- 10^{43}\,erg\,s^{-1}}$ \citep{riffel2023agnifs}, which are comparable to what we have obtained. 

The Gemini NIFS survey by \cite{bianchin2022gemini} reveals mass outflow rates in the range $\mathrm{0.005- 12.49\,M_{\odot}\,{\rm yr}^{-1}}$, and  kinetic powers corresponding to $0.005-0.7\%$ of their bolometric luminosities in the study of ionised and molecular gas kinematics in six nearby, moderately luminous ($43.43 \leq \log L_{\mathrm{bol}} \leq 44.83$) AGN hosts. At higher AGN luminosities of $\mathrm{10^{45}- 10^{48}\,erg\,s^{-1}}$, spatially resolved type 1 AGN show similar trends, with [O\,{\sc iii}]-based ionised mass outflow rates and kinetic powers increasing with bolometric luminosity \citep{kakkad2020super}.

\begin{figure}[htbp]
    \centering
    \includegraphics[width=\columnwidth]{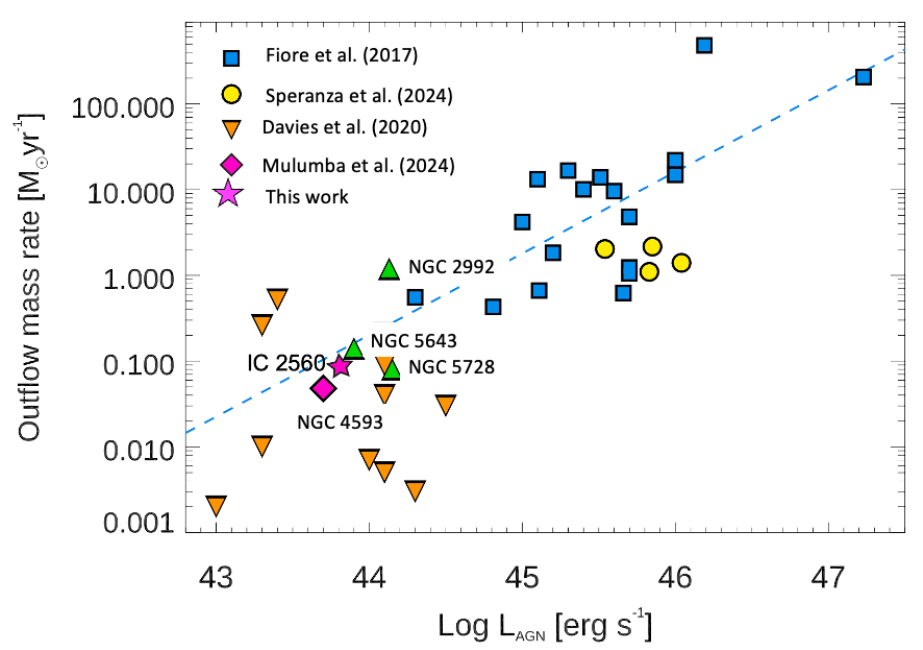}
   
\caption{Ionised mass outflow rate as a function of AGN bolometric luminosity. The blue squares show the ionised outflows compiled by \citet{fiore2017agn}, with the dashed blue line indicating their best-fitting relation. Yellow circles and orange triangles represent the QSOFEED type 2 quasars from \citet{speranza2024multiphase} and nearby Seyfert galaxies from \citet{davies2020ionized}, respectively. Green triangles indicate NGC\,2992 \citep{zanchettin2023ngc}, NGC\,5643 \citep{garcia2021multiphase}, and NGC\,5728 \citep{shimizu2019multiphase}. The pink diamond marks NGC\,4593 \citep{mulumba2024gas}, while the pink star denotes IC\,2560 from this work.}
    \label{fig.9}
\end{figure}

Figure \ref{fig.9} shows the empirical relation at $z<0.5$ between outflow
mass rate and AGN luminosity from \cite{fiore2017agn}. The AGN were all assumed to have the same electron density and radius (200\,cm$^{-3}$ and 1 kpc), resulting in higher outflow mass rates than those derived from the expressions used in this paper. The same figure shows ionised outflow measurements reported by \cite{davies2020ionized}, which had accurate measurements for the electron density. Ionised outflows from type 2 quasars from the QSOFEED sample were also reported by \citet{speranza2024multiphase}. These outflows are below the scaling relation due to their large radii (between 3 and 12\,kpc) and high electron densities ($300-1000$\,cm$^{-3}$), which were also measured from the [S\,{\sc ii}] emission lines. \cite{mulumba2024gas} studied the characteristics of the ionised outflows in NGC 4593 and obtained a value slightly below the line fit, with outflow radius values of $\sim340$\,pc and an electron density of 400\,cm$^{-3}$ using the [S\,{\sc ii}] emission lines. At the bolometric luminosity of IC\,2560, a mass-loss rate of $\sim 0.1\,M_\sun\,{\rm yr}^{-1}$ is expected from the \cite{fiore2017agn} empirical relation (see Fig.~\ref{fig.9}). The value we estimate from the MUSE observations is $\dot{M}_{\rm out} = (8.0 \pm 2.1)\times 10^{-2}\,M_{\odot}\,\mathrm{yr^{-1}}$, which is fully consistent with the empirical relation.
When placed on established ($\dot{M}_{\rm out}$- $L_{\rm bol}$) and ($\dot{E}_{\rm kin}$- $L_{\rm bol}$) relations (e.g., \citealt{fiore2017agn,davies2020ionized}), the IC 2560 outflow appears at the lower end of the distribution, consistent with its low coupling efficiency. These comparisons support the interpretation that ionised outflows in low-luminosity Seyferts represent a weaker feedback mode relative to more luminous AGN.

\subsection{Maser disc and/\,or radio jet as a possible driver of the ionised outflow?}
IC 2560 is known to host a sub-parsec $\mathrm{H_2O}$ megamaser disc. The rotation axis of this nearly edge-on Keplerian maser disc with a position angle of $-46^\circ$ is almost perpendicular to the large-scale galactic disc \citep{ishihara2001water, yamauchi2012water}. The misaligned structure of the two discs is closely associated with accretion onto the central supermassive black hole \citep{pjanka2017circumnuclear}.  Molecular gas observations of megamaser galaxies show ubiquitous nuclear disturbances, suggesting a link between large-scale gas properties and the existence of megamasers \citep{liang2024wisdom}. Recent studies show that megamaser galaxies frequently exhibit kinematic disturbances or non-circular motions linked to nuclear radio structures or disc–wind interactions \citep{Kuo2020_MCP_XII}.

High angular resolution ALMA observations of NGC\,1068 \citep{GarciaBurillo2014_NGC1068} have spatially resolved the high-velocity counter-rotating molecular gas emissions in the central regions. The off-centred maser spots nearly overlap with a ring-like molecular gas structure, tracing an evolving shock-like structure, which appears to be energized by interaction between the radio jet and circumnuclear medium (e.g., in \citealt{kondratko2006discovery, impellizzeri2019counter, hagiwara2024off}). 

A close connection between maser discs, radio jets, and multiphase outflows has been reported in nearby systems such as NGC\,1068 and NGC\,613, where even relatively weak jets can significantly perturb the circumnuclear medium while maintaining low coupling efficiencies (e.g., \citealt{GarciaBurillo2014_NGC1068, Audibert2019_NGC613}). 
Recent observational studies have demonstrated that even low-power radio jets  ($P_{\mathrm{jet}} \sim 10^{44}\,\mathrm{erg\,s^{-1}}$) can significantly influence the kinematics of the interstellar medium on sub-kiloparsec scales. \cite{venturi2021magnum} studies of four nearby Seyfert galaxies from the MAGNUM survey, each hosting a small-scale (1 kpc) low-power radio jet that has small inclinations ($45^\circ$) with respect to the galaxy disc. The results show enhanced ionised gas velocity dispersions (up to $\sim 800\text{--}1000\,\mathrm{km\,s^{-1}}$) extending perpendicular to the AGN ionisation cones and the jet axis. The observed phenomenon is interpreted as due to the action of the jets perturbing the gas in the galaxy disc.

Using the MEGARA observations of the moderate-luminosity galaxy NGC 2110, \cite{de2023radio} reported an ionised gas outflow component with high values of velocity dispersion (up to $\sim 700\mathrm{km\,s^{-1}}$) confined to the central 400 pc, which coincides with the linear part of the radio jet detected in the galaxy.
 
Several previous studies use galaxies that host powerful molecular outflows show that the mass outflow rate increases with AGN luminosity \citep{cicone2014massive, fiore2017agn,fluetsch2019cold}. However, recent studies using luminous AGN including the QSO2s \citep{almeida2022diverse,  audibert2023jet,speranza2024multiphase, audibert2025molecular} show deviations from these previous classical scaling relations. The observations have demonstrated that low-power jets ($P_{\mathrm{jet}} \sim 10^{42} - 10^{44}\,\mathrm{erg\,s^{-1}}$)
can couple very efficiently to the interstellar medium (ISM), particularly in gas-rich and clumpy environments.

To investigate the possible role of the jet in IC 2560 as a driver of the observed outflows, we overlay contours tracing the 183 GHZ radio continuum. It is slightly elongated towards the SW direction which could indicate the presence of a compact jet. We compute the estimated jet mechanical power. Recent studies show that a compact nuclear radio emission has been detected in IC\, 2560 at 33 GHz, which is interpreted as evidence for a weak radio jet or collimated nuclear outflow \citep{kamali2017radio}. At this frequency, the flux density is 2 mJy \citep{kamali2017radio}. Using a spectral index of $\alpha = -0.7$ from the  \cite{birzan2008radiative} relation, we obtain a jet power of $P_{\mathrm{jet}} = 1 \times 10^{43}\,\mathrm{erg\,s^{-1}}$ thus placing IC 2560 in the regime of low-to-moderate power radio jets. 

We also estimate the jet's coupling efficiency using the relation shown in \cite{audibert2025molecular} defined as $\epsilon_{\text{jet}} = \dot{E}_{\text{out}} / P_{\text{jet}}$. From the kinetic energy of $\dot{E}_{\rm kin} \approx (1.3 \pm 0.4)\times 10^{39}\,\mathrm{erg\,s^{-1}}$. obtained above, we obtain a jet coupling efficiency of $\epsilon_{\text{jet}} = 1.3 \times 10^{-4}$, which is $\epsilon_{\text{jet}} = 0.013\pm 0.004\%$.
Although IC 2560 does not host a powerful classical radio jet, these results are consistent with jet coupling efficiencies of the QSO2s at low redshifts reported by \citet{girdhar2024quasar}, of $0.05-4\%$ and also with simulations of jet-ISM interactions \citep{mukherjee2018relativistic, meenakshi2022modelling}. \cite{audibert2025molecular} and the references therein indicate that observable molecular outflows can be launched by low-power jets often detected in radio-quiet AGN. Quasar observations by \cite{ulivi2024feedback} show that low-power radio jets can cause significant turmoil and turbulence in the interstellar medium.

The observed outflow velocities and low coupling efficiency in IC\,2560 indicate a weak mode of jet-driven feedback. This is a  scenario in which nuclear radio activity contributes to the feedback process. The presence of both a maser disc and nuclear radio emission provides important context for interpreting the ionised gas kinematics observed in this galaxy. 
 
\section{Conclusions}
\label{sec:Conclusions } 

We present a detailed kinematic and energetic analysis of the central region of the Seyfert 2 galaxy IC\,2560 using archival VLT/MUSE-WFM integral field spectroscopy. The data reveal a complex nuclear structure, including a nuclear bar oriented along the NW--SE direction and a bright central nucleus. The stellar velocity field indicates the presence of both a main and a nuclear disc, consistent with a rotation-dominated circumnuclear stellar population with velocity amplitudes of up to $\pm 120\,\mathrm{km\,s^{-1}}$.

In the ionised gas, we separate a rotating disc component from a distinct outflow component. The outflow exhibits a biconical geometry with velocities up to $ 180 \pm 12\,\mathrm{km\,s^{-1}}$ and a velocity dispersion of up to $80 \pm 5\,\mathrm{km\,s^{-1}}$, confirming the presence of ionised outflowing gas previously suggested in lower-resolution studies \citep{schulz2003rotation}. The high spatial resolution of MUSE enables a robust two-component decomposition, allowing a detailed characterisation of the gas kinematics in the nuclear region.
We derive a mass outflow rate of $\dot{M}_{\rm out} = (8.0 \pm 2.1)\times 10^{-2}\,M_{\odot}\,\mathrm{yr^{-1}}$ and a kinetic power of $\dot{E}_{\rm kin} \approx (1.3 \pm 0.4)\times 10^{39}\,\mathrm{erg\,s^{-1}}$, corresponding to a very low kinetic coupling efficiency of $\epsilon \approx 0.002\%$. The inferred mass outflow rate is consistent with empirical scaling relations between outflow rate and AGN luminosity \citep{fiore2017agn} for the outflow component. Diagnostic BPT analysis confirms that the inner $\sim 5\arcsec$ region is dominated by AGN photoionisation. We also derive a radio jet with power $P_{\rm jet} = 1 \times 10^{43}\,\mathrm{erg\,s^{-1}}$, corresponding to a jet coupling efficiency of $\epsilon_{\rm jet} = (0.013 \pm 0.004)\%$. 
Although radiative AGN feedback alone could in principle contribute to driving gas outflows, the low coupling efficiency, combined with the presence of a compact radio jet and the spatial association with water megamaser emission, strongly suggests that the outflow is jet-driven. This interpretation is further supported by the requirement for an efficient mechanical energy injection mechanism to account for the observed kinematics in a low-luminosity AGN such as IC\,2560.

These results highlight the capability of MUSE to resolve multi-component gas kinematics in nearby low-luminosity AGN, where earlier studies lacked the spatial resolution to disentangle disc and outflow components. Future higher-resolution optical and radio observations will be essential to further constrain the coupling between the compact jet, the maser-emitting molecular gas, and the ionised outflow, and to fully determine the dominant driving mechanism in IC\,2560.

\vspace{\baselineskip}
\begin{acknowledgements}
\footnotesize
This research was supported by a grant from the European Astronomical Society, thanks to the generous support of the MERAC Foundation and Springer Verlag. We acknowledge support from the Spanish Agencia Estatal de Investigaci\'on del Ministerio de Ciencia, Innovaci\'on y Universidades (MCIU/AEI) and the European Regional Development Fund (ERDF) under the grants ``The structure and evolution of galaxies and their outer regions'' with reference PID2022-136505NB-I00/10.13039/501100011033, ``The relic galaxy NGC 1277 as a key to understanding massive galaxies at cosmic noon'' with reference PID2023-149139NB-I00, and ``Tracking active galactic nuclei feedback from parsec to kiloparsec scales'', with reference PID2022$-$141105NB$-$I00. Co-funded by the European Union (MSCA Doctoral Network EDUCADO, GA 101119830 and Widening Participation, ExGal-Twin, GA 101158446). DM thanks the Instituto de Astrof\'\i sica de Canarias (IAC) for hospitality during a visit, and for allowing the remote use of their super-computers to process the data used in this work.

This work is partly based on the public data released from MUSE-WFM on the VLT, operated by ESO, obtained under programme ID NO.098.B, and makes use of the following ALMA data: ADS/JAO.ALMA\#2021.1.01295.S and ADS/JAO.ALMA\#2018.1.00321.S. ALMA is a partnership of ESO (representing its member states), NSF (USA) and NINS (Japan), together with NRC (Canada), NSTC and ASIAA (Taiwan), and KASI (Republic of Korea), in cooperation with the Republic of Chile. The Joint ALMA Observatory is operated by ESO, AUI/NRAO and NAOJ.
\end{acknowledgements}
\bibliographystyle{aa}
\bibliography{refs}
\end{document}